\documentclass[10pt,a4paper]{article}
\usepackage[utf8]{inputenc}
\usepackage[T1]{fontenc}
\usepackage[english]{babel}
\usepackage{newtxtext}
\usepackage{newtxmath}
\usepackage[fontsize=9.0bp]{scrextend}
\usepackage{amsmath}
\usepackage{amsfonts}
\usepackage{bm}
\usepackage{graphicx}
\usepackage[pdfa,pdfproducer={},pdfcreator={}]{hyperref}
\usepackage{url}
\usepackage{mathtools}
\mathtoolsset{showonlyrefs=true}
\usepackage{xcolor}
\usepackage{colortbl}
\definecolor{bleudefrance}{rgb}{0., 0.37, 0.67}
\hypersetup{colorlinks=true,citecolor={bleudefrance},allcolors={bleudefrance},linkbordercolor={white}}
\usepackage{microtype}
\microtypesetup{protrusion=true,expansion=true,tracking=false,spacing=true,final}
\usepackage{extdash}
\usepackage[small,compact]{titlesec}
\titleformat{\section}{\sffamily\bfseries\scshape\normalsize}{\arabic{section}}{1em}{\raggedright\MakeUppercase}
\titleformat{\subsection}{\sffamily\bfseries\small}{\arabic{section}.\arabic{subsection}}{1em}{\raggedright}
\titleformat{\subsubsection}{\sffamily\itshape\small}{\arabic{section}.\arabic{subsection}.\arabic{subsubsection}}{1em}{\raggedright}
\titlespacing{\subsubsection}{0pt}{*4}{*1}
\titlespacing{\subsection}{0pt}{*4}{*1}
\titlespacing{\section}{0pt}{*4}{*1}
\usepackage{fancyhdr}
\usepackage[left=1.350cm,right=1.350cm,top=1.5cm,bottom=2.00cm]{geometry}
\usepackage[backend=bibtex,isbn=true,url=true,eprint=false,bibstyle=numeric,sorting=none,style=numeric-comp,punctfont=false,date=year,maxbibnames=10,minbibnames=10]{biblatex}

\DeclareFieldFormat{pages}{#1}
\AtEveryBibitem{\clearfield{note}\ifentrytype{article}{\clearfield{url}\clearfield{urldate}\clearfield{issn}}{}}
\DeclareFieldFormat{doi}{\textsc{doi}\addcolon\space\ifhyperref{\href{https://doi.org/#1}{#1}}{#1}}
\DeclareCiteCommand{\citenum}{}{\printfield{labelnumber}}{}{}
\bibliography{bibs}
\usepackage{ragged2e}
\usepackage{booktabs}
\usepackage{tabularx}

\usepackage{placeins}
\newcommand{\Letter}{\textsuperscript{*}}
\usepackage{float}
\restylefloat{table}
\usepackage{caption}
\AddToHook{env/tabular/begin}{\footnotesize}
\usepackage{abstract}
\usepackage{orcidlink}
\usepackage{multicol}
\newcommand{\IG}{\mathrm{IG}}
\newcommand{\Nrm}{\mathcal{N}}
\newcommand{\E}{\mathbb{E}}
\newcommand{\Var}{\mathrm{Var}}
\newcommand{\dd}{\mathrm{d}}
\newcommand{\RePart}{\operatorname{Re}}
\newcommand{\erfc}{\operatorname{erfc}}
\usepackage[mathlines,displaymath]{lineno}
\begin{document}

\title{\Large\textsf{\textbf{Exact Analytic Time-Domain Solution of the Generalized Lumped Kinetic Model of Linear Chromatography}}}

\author{\small \textsf{Hern\'an R. S\'anchez}{\scriptsize\Letter}\orcidlink{0000-0003-1058-3396}}
\date{}
\maketitle

\begin{center}
	{\vspace{-0.5cm}\small Instituto de F\'isica de L\'iquidos y Sistemas Biol\'ogicos, UNLP-CONICET, La Plata, 1900, Argentina
		
		\footnotesize {\scriptsize\Letter} \textsf{\href{mailto:hernan.sanchez@quimica.unlp.edu.ar}{hernan.sanchez@quimica.unlp.edu.ar}}}
\end{center}

\vspace{-0.3cm}

\begin{abstract}
	For more than seven decades, the lumped kinetic model has been central to the theory of linear chromatography, yet an exact analytic expression for its time-domain elution profile has remained unavailable, even for a single retention mechanism. Here, such an expression is derived for advective--dispersive transport coupled with an arbitrary number of first-order retention mechanisms and extended to account for a Gaussian distribution of injection times.
	The resulting profile is represented by a series expansion in time-dependent basis functions, with coefficients given by finite sums. 
	These basis functions are expressed in terms of finite sums of parabolic cylinder functions for positive injection-time variance and reduce to Laguerre functions for impulse injection.
	The parameter derivatives of the elution-time probability density function are obtained as expansions in the same basis. Recurrence relations are derived for evaluating the expansion coefficients and the basis functions.
\end{abstract}

\begin{multicols}{2}
\setlength{\parindent}{1.0em}

\section{Introduction}

The lumped kinetic model is one of the cornerstones of the theory of linear chromatography. Its origins date back to 1952, and extensions accounting for multiple retention mechanisms have been established for more than half a century. Yet an exact analytic expression for its time-domain elution profile has remained unavailable, even for a single retention mechanism.

In the macroscopic formulation introduced by Lapidus and Amundson~\cite{LapidusAmundson1952}, mobile-phase transport is described by advection and axial dispersion, and exchange between the mobile and stationary phases by first-order kinetics; the effective axial dispersion coefficient accounts for molecular diffusion and multipath (eddy) dispersion. Generalizations accounting for heterogeneous mass-transfer kinetics were developed by Villermaux~\cite{Villermaux1974}. In parallel, the stochastic theory initiated by Giddings and Eyring in 1955~\cite{EyringGiddings1955} and extended to heterogeneous retention by McQuarrie~\cite{McQuarrie1963} describes chromatographic transport and retention in terms of the probability laws characterizing the migration of individual solute particles. Under linear detection, the analyte-specific contribution to the chromatographic signal is proportional to the probability density function (PDF) of the single-particle elution time. The equivalence of the peak profiles obtained from the macroscopic and stochastic formulations was established for dispersive transport with a single retention mechanism~\cite{felinger2004}.

Exact time-domain solutions have remained confined to restricted cases of this general model. In the absence of mobile-phase axial dispersion and for a single retention mechanism, the stochastic formulation yielded a closed-form elution-time distribution~\cite{EyringGiddings1955}, whereas incorporating axial dispersion with a single retention mechanism yielded an exact integral representation~\cite{LapidusAmundson1952}. The expressions obtained in early time-domain treatments of heterogeneous retention kinetics were found to be inadequate for practical calculation~\cite{felinger2004}. The mathematical treatment in the transform domain was considerably simplified by the characteristic-function formulation of Dondi and Remelli~\cite{Dondi1986}, subsequently extended to multiple retention mechanisms~\cite{Cavazzini1999} and mobile-phase dispersion~\cite{felinger1999stochastic}. For models admitting elementary closed-form solutions in the transform domain, calculation of the time-domain profiles has generally relied on numerical inversion, from Villermaux's 1974 transfer-function formulation~\cite{Villermaux1974} to stochastic formulations developed as recently as 2026~\cite{Mirzahosseini2026}.

Until recently, no analytic time-domain expression accounted simultaneously for all principal transport, injection, and retention mechanisms contributing to peak formation. The first such expression~\cite{Sanchez2026} and its subsequent generalizations~\cite{Sanchez2026b,Sanchez2026c} were derived through physically and mathematically justified approximations to the lumped kinetic model.

In the present work, an exact analytic expression for the time-domain elution profile corresponding to the generalized lumped kinetic model is derived. This expression accounts simultaneously for advective transport, molecular diffusion and eddy dispersion, an arbitrary number of first-order retention mechanisms, and a Gaussian distribution of injection times. 
The elution-time PDF is represented by a convergent series obtained from the Laguerre expansion of the intracolumn residence-time density, with coefficients expressed, for a given Laguerre scale, as explicit finite sums in terms of the parameters governing transport and retention in the column. The variance of the injection times enters exclusively through the temporal basis functions, which for positive variance are given by finite sums involving parabolic cylinder functions. Expansions of the derivatives of the elution-time PDF with respect to the retention parameters, the effective axial dispersion coefficient, and the variance of the injection times are derived in the same basis, together with recurrence relations for fast numerical evaluation.

\section{Analytic time-domain solution}\label{sec:solution}

\subsection{Model formulation and generating function}\label{sec:model}

An axially homogeneous chromatographic column is considered. The transport and kinetic parameters are treated as constants,
an approximation appropriate for linear chromatography under isocratic and isothermal conditions.
 Axial transport occurs exclusively in the mobile phase and is described by advection at a constant mean linear velocity $v>0$ and axial dispersion with effective coefficient $D_{\mathrm{eff}}>0$, which includes the contributions from molecular diffusion and eddy dispersion. For a given solute, $M\in\mathbb N_0$ retention mechanisms are considered. During its passage through the column, a solute particle may undergo zero or more retention events through each mechanism. Each event begins when the particle is retained by the stationary phase and ends when the particle returns to the mobile phase.

Let the random variable $T_m$ represent the cumulative time spent by a solute particle in the mobile phase between its entry into the column and its first arrival at the axial position with coordinate $x>0$, measured from the inlet. The expected value of $T_m$, denoted by $\tau$, and the inverse column P\'eclet number, denoted by $\varepsilon$, are given by
\begin{equation}\label{eq:tau_eps}
	\tau := \frac{x}{v}, \qquad \varepsilon := \frac{D_{\mathrm{eff}}}{xv} = \mathrm{Pe}^{-1} > 0.
\end{equation}
For advective--dispersive transport in a semi-infinite column, $T_m$ follows an inverse Gaussian (IG) distribution, $T_m\sim\IG\bigl(\tau,\tau/(2\varepsilon)\bigr)$, in the mean--shape parametrization~\cite{felinger2004,Sanchez2026}.

Let $N_j$ denote the random variable representing the number of retention events associated with mechanism $j$ ($j=1,\ldots,M$). For a particle residing in the mobile phase, the hazard rate for retention through mechanism $j$ is assumed to have the constant value $\lambda_j\ge0$. Conditional on $T_m=t_m$, where $t_m>0$ is a realization of $T_m$, the variables $N_j$ are independent and Poisson-distributed with expected values $\lambda_j t_m$. The unconditional expectation of $N_j$ is $\Lambda_j:=\lambda_j\tau$.

Let the random variable $Y_{j,r}$ represent the duration of the $r$-th retention event associated with mechanism $j$. During each retention event, a constant hazard rate $\theta_j^{-1}$ (with $\theta_j>0$) is assumed for release back into the mobile phase, corresponding to first-order release kinetics.  
Conditional on $T_m$ and $\{N_j\}$, the exponentially distributed variables $Y_{j,r}$ ($r=1,\ldots,N_j$), with expected value $\theta_j$, are assumed to be mutually independent.
Let $T_{s,j}$ and $T$ denote the random variables representing the total time spent in the stationary phase during events of mechanism $j$ and the total time elapsed between entry into the column and first arrival at axial position $x$, respectively. Then,
\begin{equation}\label{eq:T0_def}
	T = T_m + \sum_{j=1}^{M} T_{s,j}, \qquad T_{s,j} := \sum_{r=1}^{N_j} Y_{j,r},
\end{equation}
where $T_{s,j}=0$ when $N_j=0$. The random variables $T_{s,j}$ are independent conditional on $T_m$.

Let the random variable $T_{\mathrm{inj}}$, independent of $T$, represent the entry time. The time origin is chosen such that $\E[T_{\mathrm{inj}}]=0$. Let $I:=\Var[T_{\mathrm{inj}}]$. For $I>0$, $T_{\mathrm{inj}}\sim\Nrm(0,I)$; for an impulse injection ($I=0$), $T_{\mathrm{inj}}=0$ with probability one. The first-arrival time at axial position $x$, measured relative to the chosen time origin, is referred to here as the  elution time and is represented by the random variable
\begin{equation}\label{eq:T_def}
	T_I = T + T_{\mathrm{inj}}.
\end{equation}

For a complex transform variable $z$ with $\RePart z\le0$, the conditional moment-generating function (MGF) of $T_{s,j}$ is~\cite{Sanchez2026} $\E[e^{zT_{s,j}}\mid T_m=t_m]=\exp[t_m\lambda_j\theta_j z/(1-\theta_j z)]$. By conditional independence given $T_m$,
\begin{equation}\label{eq:MGF_cond_T0}
	\E\!\left[e^{z T} \mid T_m = t_m\right] = \exp\!\left[\frac{t_m}{\tau} S(z)\right],
\end{equation}
where
\begin{equation}\label{eq:S_def}
	S(z) := \tau z + \sum_{j=1}^{M} \frac{\Lambda_j \theta_j z}{1 - \theta_j z}.
\end{equation}
By the law of total expectation and Eq.~\eqref{eq:MGF_cond_T0}, the unconditional MGF of $T$ is
\begin{equation*}
	F_0(z) := \E[e^{zT}]
	= \E\!\left[\E[e^{zT}\mid T_m]\right]
	= \E\!\left[e^{T_m S(z)/\tau}\right].
\end{equation*}
The MGF of $T_m$, expressed in terms of the model parameters, is
\begin{equation*}
	\E[e^{qT_m}]
	= \exp\left[
	\frac{1-\sqrt{1-4\varepsilon\tau q}}{2\varepsilon}
	\right],
	\qquad \RePart q\le0.
\end{equation*}
Thus, $F_0(z)$ is obtained by evaluating this MGF at $q=S(z)/\tau$.
The principal square root is used throughout.
Since $T_I=T+T_{\mathrm{inj}}$ and the two contributions are independent, the MGF of $T_I$ is the product of $F_0(z)$ and the injection-time MGF $e^{Iz^2/2}$. Hence,
\begin{equation}\label{eq:F0_FT}
	F_0(z) = e^{G(z)}, \qquad
	F_I(z) := \E[e^{z T_I}] = e^{G(z) + I z^2 / 2}.
\end{equation}
The PDFs of $T$ and $T_I$ are denoted by $f_0$ and $f_I$, respectively. The cumulant-generating function (CGF) of $T$ is
\begin{equation}\label{eq:G_def}
	G(z) := \frac{1 - \sqrt{1 - 4\varepsilon S(z)}}{2\varepsilon} = \frac{2 S(z)}{1 + \sqrt{1 - 4\varepsilon S(z)}}.
\end{equation}
The second expression in Eq.~\eqref{eq:G_def} avoids subtractive cancellation when $|4\varepsilon S(z)|\ll 1$
and makes explicit the limit $G(z)\to S(z)$ as $\varepsilon\to0$ at fixed $\tau$, $\Lambda_j$, and $\theta_j$.

For $\RePart z\le0$, define
\begin{equation}\label{eq:R_def}
	R(z) := \sqrt{1 - 4\varepsilon S(z)}.
\end{equation}
Since $\RePart S(z)\le0$ in this domain, the principal square root satisfies $\RePart R(z)\ge1$. Consequently, $R(z)$ has no zeros in this domain, and no singularities arise from the factors $1/R(z)$ appearing in the subsequent expressions.

For the series expansions and differentiation that follow, it is convenient to express $R(z)$ in terms of $G(z)$ and to relate $G(z)$ to $S(z)$ without involving the square root. From Eq.~\eqref{eq:G_def}, it follows that
\begin{equation}\label{eq:G_quad}
	R(z) = 1 - 2\varepsilon G(z) , \qquad G(z) - \varepsilon G(z)^2 = S(z).
\end{equation}

\subsection{Laguerre representation and coefficient generating function}\label{sec:laguerre_rep}

To obtain a time-domain series whose coefficients can be determined analytically from $F_0(z)$, the density $f_0$ is expanded in Laguerre functions. For a positive scale parameter $\alpha$ with dimensions of inverse time, the Laguerre functions of the real time variable $t$ are defined by
\begin{equation}\label{eq:phi_def}
	\phi_n(t;\alpha) := e^{-\alpha t / 2} L_n(\alpha t), \qquad t \ge 0,\quad n = 0,1,2,\ldots,
\end{equation}
where $L_n$ denotes the ordinary Laguerre polynomial of degree $n$. The rescaled functions $\{\sqrt{\alpha}\,\phi_n(\cdot;\alpha)\}_{n=0}^{\infty}$ form a complete orthonormal basis of $L^2(0,\infty)$~\cite[\S18.2--18.3]{NIST:DLMF}.

For $D_{\mathrm{eff}}>0$, $f_0$ is a smooth, bounded probability density supported on $[0,\infty)$ and hence belongs to $L^2(0,\infty)$.
Its Laguerre expansion is~\cite[\S18.18(i)]{NIST:DLMF}
\begin{equation}\label{eq:f0_series}
	f_0(t) = \sum_{n=0}^{\infty} a_n \phi_n(t;\alpha), \qquad a_n = \alpha \int_0^{\infty} f_0(t)\,\phi_n(t;\alpha)\,\dd t.
\end{equation}
For a function expanded in Laguerre functions, the generating function of the expansion coefficients can be obtained from its Laplace transform using a bilinear transformation~\cite{Tricomi1935,Widder1935,AbateChoudhuryWhitt1996}. Substituting $u=\alpha t$ into $\int_0^\infty e^{zt}\phi_n(t;\alpha)\,\dd t$ yields $\alpha^{-1}\int_0^\infty e^{-(1/2-z/\alpha)u}L_n(u)\,\dd u$. Using the identity $\int_0^\infty e^{-su}L_n(u)\,\dd u=(s-1)^n/s^{n+1}$ ($\RePart s>0$)~\cite[Eq.~18.17.34]{NIST:DLMF}, one obtains
\begin{equation}\label{eq:phi_mgf}
	\begin{aligned}
		\int_0^\infty e^{zt}\phi_n(t;\alpha)\,\dd t
		&=\frac{1}{\alpha/2-z}
		\left(\frac{z+\alpha/2}{z-\alpha/2}\right)^n\\
		&=\frac{1-w}{\alpha}w^n,
		\qquad \RePart z<\frac{\alpha}{2},
	\end{aligned}
\end{equation}
where
\begin{equation}\label{eq:w_map}
	w:=\frac{z+\alpha/2}{z-\alpha/2},
	\qquad
	z(w)=-\frac{\alpha}{2}\frac{1+w}{1-w}.
\end{equation}

For $\RePart z<0$, which corresponds to $|w|<1$ under Eq.~\eqref{eq:w_map}, the $L^2$ convergence of the Laguerre expansion permits termwise integration against $e^{zt}$. Using Eq.~\eqref{eq:phi_mgf} gives
\begin{align*}
	F_0(z)
	&=\sum_{n=0}^{\infty}a_n\int_0^\infty e^{zt}\phi_n(t;\alpha)\,\dd t\\
	&=\frac{1-w}{\alpha}\sum_{n=0}^{\infty}a_nw^n.
\end{align*}
Rearranging yields the coefficient generating function
\begin{equation}\label{eq:A_gen}
	A(w):=\sum_{n=0}^{\infty}a_nw^n
	=\frac{\alpha}{1-w}F_0(z(w))
	=\frac{\alpha}{1-w}e^{\tilde{G}(w)},
	\qquad |w|<1,
\end{equation}
where $\tilde{G}(w):=G(z(w))$ and $\tilde{S}(w):=S(z(w))$. Thus, the coefficients of the Laguerre expansion of the unknown density $f_0$ coincide with the Maclaurin coefficients of the known function $A$:
\begin{equation*}
	a_n=\frac{1}{n!}\left.\frac{\dd^n A(w)}{\dd w^n}\right|_{w=0}.
\end{equation*}
The problem of obtaining the time-domain density $f_0$ is thereby reduced to determining the coefficients of a power series.

\subsection{Finite-sum expressions for the expansion coefficients}\label{sec:coeff_explicit}
To determine the coefficients $a_n$ of $A(w)$, it is convenient to exploit its dependence on $\tilde{G}(w)$ through Eq.~\eqref{eq:A_gen} and, in turn, the dependence of $\tilde{G}(w)$ on $\tilde{S}(w)$ through Eq.~\eqref{eq:G_def}:
\begin{equation*}
	\tilde{G}(w)=\frac{1-\sqrt{1-4\varepsilon\tilde{S}(w)}}{2\varepsilon}.
\end{equation*}
Accordingly, $\tilde{S}(w)$ and $\tilde{G}(w)$ are expanded about $w=0$ as
\begin{equation}\label{eq:SG_series}
	\tilde{S}(w)=\sum_{n=0}^{\infty}s_nw^n,\qquad
	\tilde{G}(w)=\sum_{n=0}^{\infty}g_nw^n,\qquad |w|<1.
\end{equation}

Since $\tilde{S}(w)$ is a rational function of $w$, its coefficients can be obtained directly using geometric series. Substituting Eq.~\eqref{eq:w_map} into the retention terms of Eq.~\eqref{eq:S_def} gives
\begin{equation}\label{eq:Sj_rational}
	\begin{aligned}
		\frac{\theta_j z(w)}{1-\theta_j z(w)}
		&=-\frac{\frac{\alpha\theta_j}{2}(1+w)}
		{(1+\frac{\alpha\theta_j}{2})-(1-\frac{\alpha\theta_j}{2})w}\\
		&=-\frac{\beta_j}{1+\beta_j}\frac{1+w}{1-r_jw},
	\end{aligned}
\end{equation}
where, for each retention mechanism $j$, the dimensionless quantities
\begin{equation}\label{eq:beta_r_def}
	\beta_j:=\frac{\alpha\theta_j}{2}>0,\qquad
	r_j:=\frac{1-\beta_j}{1+\beta_j}\in(-1,1)
\end{equation}
have been introduced so that the reciprocal of the denominator can be expanded as a geometric series. Since $|r_j|<1$, for $|w|<1$ one obtains
\begin{equation*}
	\begin{aligned}
		\frac{\theta_j z(w)}{1-\theta_j z(w)}
		&=-\frac{\beta_j}{1+\beta_j}(1+w)\sum_{n=0}^{\infty}r_j^nw^n\\
		&=-\frac{\beta_j}{1+\beta_j}
		-\frac{\alpha\theta_j}{(1+\beta_j)^2}\sum_{n=1}^{\infty}r_j^{n-1}w^n.
	\end{aligned}
\end{equation*}
Similarly, expanding the mobile-phase term gives
\begin{equation*}
	\tau z(w)=-\frac{\alpha\tau}{2}\frac{1+w}{1-w}
	=-\frac{\alpha\tau}{2}-\alpha\tau\sum_{n=1}^{\infty}w^n.
\end{equation*}
Substituting both expansions into $\tilde{S}(w)$ and identifying the coefficients of each power of $w$ yields
\begin{equation}\label{eq:s0_sn}
	\begin{aligned}
		s_0&=-\frac{\alpha\tau}{2}-\sum_{j=1}^{M}\frac{\Lambda_j\beta_j}{1+\beta_j},\\
		s_n&=-\alpha\left[\tau+\sum_{j=1}^{M}\frac{\Lambda_j\theta_jr_j^{n-1}}{(1+\beta_j)^2}\right],\qquad n\geq1.
	\end{aligned}
\end{equation}

The zeroth-order coefficient $g_0$ is obtained by evaluating Eq.~\eqref{eq:G_def} at $z=z(0)$, where $\tilde{S}(0)=s_0<0$:
\begin{equation}\label{eq:g0_R0}
	g_0=\frac{2s_0}{1+\sqrt{1-4\varepsilon s_0}}.
\end{equation}
The remaining coefficients $g_n$ ($n\geq1$) are obtained by expanding the square root in Eq.~\eqref{eq:G_def}. To apply the binomial expansion
\begin{equation*}
	(1+u)^{1/2}=\sum_{m=0}^{\infty}\binom{1/2}{m}u^m,
	\qquad |u|<1,
\end{equation*}
the constant term in the argument of the square root is factored out:
\begin{equation*}
	\sqrt{1-4\varepsilon\tilde{S}(w)}
	=R_0\left(1-\frac{4\varepsilon}{R_0^2}\sum_{n=1}^{\infty}s_nw^n\right)^{1/2},
\end{equation*}
where $R_0:=R(z(0))=\sqrt{1-4\varepsilon s_0}>1$. Here, $u=-4\varepsilon R_0^{-2}\sum_{n=1}^{\infty}s_nw^n$ is continuous and vanishes at $w=0$. Hence, the condition $|u|<1$ is satisfied in a neighborhood of $w=0$, which suffices to determine the Maclaurin coefficients $g_n$. Substituting the binomial expansion of the square root into Eq.~\eqref{eq:G_def} gives
\begin{equation*}
	\begin{aligned}
		\tilde{G}(w)
		&=\frac{1}{2\varepsilon}-\frac{R_0}{2\varepsilon}
		\sum_{m=0}^{\infty}\binom{1/2}{m}
		\left(-\frac{4\varepsilon}{R_0^2}\sum_{n=1}^{\infty}s_nw^n\right)^m\\
		&=g_0-\frac{R_0}{2\varepsilon}
		\sum_{m=1}^{\infty}\binom{1/2}{m}
		\left(-\frac{4\varepsilon}{R_0^2}\right)^m
		\left(\sum_{n=1}^{\infty}s_nw^n\right)^m,
	\end{aligned}
\end{equation*}
where the term $m=0$ has been separated using $g_0=(1-R_0)/(2\varepsilon)$. The $m$-th power of the series is expanded by repeated Cauchy products:
\begin{equation*}
	\left(\sum_{n=1}^{\infty}s_nw^n\right)^m
	=\sum_{n=m}^{\infty}w^n
	\sum_{\substack{i_1+\cdots+i_m=n\\i_\ell\geq1}}
	\prod_{\ell=1}^{m}s_{i_\ell}.
\end{equation*}
Substituting this expansion into $\tilde{G}(w)$ and reversing the order of summation according to
\begin{equation*}
	\sum_{m=1}^{\infty}\sum_{n=m}^{\infty}
	=\sum_{n=1}^{\infty}\sum_{m=1}^{n}
\end{equation*}
gives
\begin{equation*}
	\tilde{G}(w)={}g_0-\frac{R_0}{2\varepsilon}
	\sum_{n=1}^{\infty}w^n\sum_{m=1}^{n}\binom{1/2}{m}
	\left(-\frac{4\varepsilon}{R_0^2}\right)^m
		\sum_{\substack{i_1+\cdots+i_m=n\\i_\ell\geq1}}
		\prod_{\ell=1}^{m}s_{i_\ell}.
\end{equation*}
Identifying the coefficients of $w^n$ in Eq.~\eqref{eq:SG_series} yields
\begin{equation}\label{eq:gn_explicit}
		g_n=-\frac{R_0}{2\varepsilon}
		\sum_{m=1}^{n}\binom{1/2}{m}
		\left(-\frac{4\varepsilon}{R_0^2}\right)^m
		\sum_{\substack{i_1+\cdots+i_m=n\\i_\ell\geq1}}
		\prod_{\ell=1}^{m}s_{i_\ell},\qquad n\geq1.
\end{equation}

Substitution of the identity
\begin{equation*}
	\frac{1}{1-w}=\exp\left(\sum_{j=1}^{\infty}\frac{w^j}{j}\right)
\end{equation*}
into Eq.~\eqref{eq:A_gen} gives
\begin{align*}
	A(w)
	&=\alpha e^{g_0}\exp\left[
	\sum_{j=1}^{\infty}\left(g_j+\frac1j\right)w^j
	\right]\\
	&=\alpha e^{g_0}
	\prod_{j=1}^{\infty}
	\exp\left[\left(g_j+\frac1j\right)w^j\right].
\end{align*}
Expanding each exponential in its Taylor series gives
\begin{equation*}
	A(w)=\alpha e^{g_0}
	\prod_{j=1}^{\infty}
	\sum_{m_j=0}^{\infty}
	\frac{(g_j+1/j)^{m_j}}{m_j!}w^{jm_j}.
\end{equation*}
Only factors with $j\leq n$ contribute nonconstant terms
to the coefficient of $w^n$, and the indices $m_j$ must
satisfy $\sum_{j=1}^{n}jm_j=n$. Identifying the coefficients of $w^n$ therefore yields $a_0=\alpha e^{g_0}$ and
\begin{equation}\label{eq:an_explicit}
	a_n=\alpha e^{g_0}
	\sum_{\substack{
			m_1,\ldots,m_n\in\mathbb N_0\\
			\sum_{j=1}^{n}jm_j=n}}
	\prod_{j=1}^{n}
	\frac{(g_j+1/j)^{m_j}}{m_j!},
	\qquad n\geq1.
\end{equation}
Equations~\eqref{eq:s0_sn}, \eqref{eq:g0_R0},
\eqref{eq:gn_explicit}, and \eqref{eq:an_explicit}
determine every coefficient $a_n$ explicitly in terms
of the physical parameters for a given $\alpha$.

\subsection{Gaussian distribution of injection times and time-domain solution}\label{sec:injection}

For $I>0$, let $g_I(t):=(2\pi I)^{-1/2}\exp(-t^2/(2I))$ denote the density of $T_{\mathrm{inj}}\sim\Nrm(0,I)$. By independence of $T$ and $T_{\mathrm{inj}}$, and since $f_0$ vanishes for negative arguments, the density $f_I$ is given by
\begin{equation}\label{eq:fT_conv}
	f_I(t)=(f_0\ast g_I)(t)
	=\int_0^\infty f_0(t')\,g_I(t-t')\,\dd t'.
\end{equation}
The $L^2$ convergence of the series in Eq.~\eqref{eq:f0_series} and the square integrability of $g_I$ justify termwise integration, yielding $f_I(t)=\sum_{n=0}^{\infty}a_n\Psi_n(t;\alpha,I)$, where
\begin{equation}\label{eq:Psi_int}
	\Psi_n(t;\alpha,I):=
	\frac{1}{\sqrt{2\pi I}}
	\int_0^\infty e^{-\alpha t'/2}L_n(\alpha t')
	e^{-(t-t')^2/(2I)}\,\dd t'.
\end{equation}
The coefficients $a_n$ are independent of $I$, which enters the expansion exclusively through the basis functions $\Psi_n$.

For ordinary Laguerre polynomials, the polynomial expansion in Ref.~\cite[Eq.~18.5.12]{NIST:DLMF} can be written as
\begin{equation*}
	L_n(\alpha t')=
	\sum_{m=0}^{n}\binom{n}{m}
	\frac{(-\alpha t')^m}{m!}.
\end{equation*}
Substitution of this polynomial expansion into Eq.~\eqref{eq:phi_def} gives a representation of each function $\phi_n$, for $t'\geq0$, as a finite linear combination of Gamma densities of shape $m+1$ and scale $2/\alpha$,
\begin{equation*}
	f_\Gamma(t';m+1,2/\alpha)=
	\frac{(t')^m e^{-\alpha t'/2}}{m!(2/\alpha)^{m+1}}.
\end{equation*}
Specifically,
\begin{equation*}
	e^{-\alpha t'/2}L_n(\alpha t')
	=\frac{2}{\alpha}
	\sum_{m=0}^{n}\binom{n}{m}(-2)^m
	f_\Gamma(t';m+1,2/\alpha).
\end{equation*}
By substituting this identity into Eq.~\eqref{eq:Psi_int}, $\Psi_n$ can be expressed in terms of the Gaussian--Gamma convolutions appearing in the series representations derived in Refs.~\cite{Sanchez2026,Sanchez2026b,Sanchez2026c}:
\begin{equation}\label{eq:Psi_GG}
	\Psi_n(t;\alpha,I)=
	\frac{2}{\alpha}\sum_{m=0}^{n}\binom{n}{m}(-2)^m
	h_{m+1}(t;0,I,2/\alpha),
\end{equation}
where $h_\ell(t;\mu_G,\sigma_G^2,\theta)$ denotes the convolution of a Gaussian density of mean $\mu_G$ and variance $\sigma_G^2$ with a Gamma density of shape $\ell$ and scale $\theta$.

An expression for the Gaussian--Gamma convolution in terms of the parabolic cylinder function $U(a,\xi)$ was derived in Ref.~\cite{Sanchez2026c} in the context of backward recurrence. Although $\xi$ was restricted there to positive values, the integral representation of $U(a,\xi)$ used in that derivation~\cite[Eq.~12.5.1]{NIST:DLMF} is valid for all real $\xi$ when $a>-1/2$. By setting $\mu_G=0$, $\sigma_G^2=I$, $\theta=2/\alpha$, and $\ell=m+1$ in the previously derived expression for $h_\ell$, one obtains
\begin{equation*}
	\begin{aligned}
		h_{m+1}(t;0,I,2/\alpha)
		&=\frac{\alpha}{2}
		\frac{e^{-t^2/(2I)+\xi^2/4}}{\sqrt{2\pi}}\\
		&\quad\times
		\left(\frac{\alpha\sqrt I}{2}\right)^m
		U(m+\tfrac12,\xi),
	\end{aligned}
\end{equation*}
where
\begin{equation}\label{eq:xi_def}
	\xi:=\frac{\alpha\sqrt I}{2}-\frac{t}{\sqrt I}.
\end{equation}

An explicit formula for $\Psi_n$ is obtained by substituting the preceding result for $h_{m+1}$ into Eq.~\eqref{eq:Psi_GG}, whereas $\Psi_n=\phi_n$ for $I=0$. Thus, for $\alpha>0$, $D_{\mathrm{eff}}>0$, $M\in\mathbb N_0$, and $I\geq0$, the elution-time density is given by
\begin{equation}\label{eq:fT_series}
	f_I(t)=\sum_{n=0}^{\infty}a_n\Psi_n(t;\alpha,I),
\end{equation}
with
\begin{equation}\label{eq:Psi_closed}
	\Psi_n(t;\alpha,I)=
	\dfrac{e^{-t^2/(2I)+\xi^2/4}}{\sqrt{2\pi}}
    \sum_{m=0}^{n}\binom{n}{m}(-\alpha\sqrt I)^m
	U(m+\tfrac12,\xi),\quad	I>0.
\end{equation}
As $I\to0^+$, the injection-time distribution converges to a Dirac delta, and $\Psi_n(t;\alpha,I)\to\phi_n(t;\alpha)$ for $t>0$.

\section{Numerical evaluation and parameter derivatives}\label{sec:practical}

For a given Laguerre scale $\alpha$, evaluation of the first $K$ terms of Eq.~\eqref{eq:fT_series} requires the expansion coefficients $a_n$ and the temporal basis functions $\Psi_n(t;\alpha,I)$. Direct evaluation of the sums for $g_n$ and $a_n$ in Eqs.~\eqref{eq:gn_explicit} and~\eqref{eq:an_explicit}, respectively, becomes costly at high orders. For $I>0$, the alternating sum for $\Psi_n$ in Eq.~\eqref{eq:Psi_closed} can also suffer cancellation. Recurrence relations are derived here for both quantities.

\subsection{Recurrence relations for the expansion coefficients}\label{sec:coeff_rec}

A recurrence for $a_n$ can be derived from $A$ without first calculating the coefficients $g_n$. Differentiation of Eq.~\eqref{eq:A_gen} gives $A'=A/(1-w)+A\tilde G'$, where primes denote differentiation with respect to $w$. From Eq.~\eqref{eq:G_quad}, $\tilde G'=\tilde S'/\tilde R$, with $\tilde R(w):=R(z(w))$. The second term in $A'$ is therefore $\tilde S'A/\tilde R$, which motivates the definition
\begin{equation}\label{eq:H_gen}
	H(w):=\frac{A(w)}{\tilde R(w)}=\sum_{n=0}^{\infty}d_nw^n.
\end{equation}
Differentiation of $H=A/\tilde R$, followed by substitution of the expression for $A'$ and the identity $\tilde R\tilde R'=-2\varepsilon\tilde S'$, gives the second equation of the coupled system, which is
\begin{equation}\label{eq:AH_ode}
	\begin{aligned}
		A'&=\frac{A}{1-w}+\tilde S'H,\\
		\tilde R^2\left(H'-\frac{H}{1-w}\right)&=\tilde S'(A+2\varepsilon H).
	\end{aligned}
\end{equation}
From Eq.~\eqref{eq:s0_sn}, $s_n=\sum_{j=0}^M C_jr_j^{n-1}$ for $n\ge1$, with $r_0:=1$, $C_0:=-\alpha\tau$, and $C_j:=-\alpha\Lambda_j\theta_j/(1+\beta_j)^2$ for $j=1,\ldots,M$. Summing the geometric series for $\tilde S$ and differentiating gives
\begin{equation*}
	\begin{aligned}
		\tilde S(w)&=s_0+w\sum_{j=0}^M\frac{C_j}{1-r_jw},\\
		\tilde S'(w)&=\sum_{j=0}^M\frac{C_j}{(1-r_jw)^2}.
	\end{aligned}
\end{equation*}

Let $Y(w):=H'-H/(1-w)=\sum_{n\ge0}y_nw^n$. Substituting $\tilde R^2=1-4\varepsilon\tilde S$ and the expressions above for $\tilde S$ and $\tilde S'$ into Eq.~\eqref{eq:AH_ode} gives
\begin{equation*}
	\begin{aligned}
		A'&=\frac{A}{1-w}
		+\sum_{j=0}^{M}C_j\frac{H}{(1-r_jw)^2},\\
		R_0^2Y&=\sum_{j=0}^{M}C_j\frac{A+2\varepsilon H}{(1-r_jw)^2}\\
		&\quad+4\varepsilon w\sum_{j=0}^{M}C_j\frac{Y}{1-r_jw},\\
		H'&=\frac{H}{1-w}+Y,
	\end{aligned}
\end{equation*}
where $R_0^2=1-4\varepsilon s_0$. To obtain the power-series coefficients of these products recursively, consider a generic sequence $x=(x_n)_{n\ge0}$ with generating function $X(w)=\sum_{n\ge0}x_nw^n$. Expanding $(1-r_jw)^{-1}$ and $(1-r_jw)^{-2}$ in power series, multiplying by $X(w)$, and collecting terms of equal degree yields the coefficients of $w^n$ in $X(w)/(1-r_jw)$ and $X(w)/(1-r_jw)^2$, respectively:
\begin{equation*}
	\begin{aligned}
		P_{j,n}[x]&:=\sum_{k=0}^{n}r_j^{n-k}x_k,\\
		Q_{j,n}[x]&:=\sum_{k=0}^{n}(n-k+1)r_j^{n-k}x_k.
	\end{aligned}
\end{equation*}
Following the technique developed for the expansion weights in Ref.~\cite{Sanchez2026c}, both sums can be evaluated recursively, avoiding summation over all preceding coefficients at each order. Multiplying the generating-function identities $\sum_{n\ge0}P_{j,n}[x]w^n=X(w)/(1-r_jw)$ and $\sum_{n\ge0}Q_{j,n}[x]w^n=X(w)/(1-r_jw)^2$ by $1-r_jw$ and equating coefficients of $w^n$ gives
\begin{equation}\label{eq:rational_filters}
	\begin{aligned}
		P_{j,n}[x]&=r_jP_{j,n-1}[x]+x_n,\\
		Q_{j,n}[x]&=r_jQ_{j,n-1}[x]+P_{j,n}[x],
	\end{aligned}
\end{equation}
with $P_{j,-1}[x]=Q_{j,-1}[x]=0$. 
Using these auxiliary sums and equating coefficients of $w^n$ in the coupled system and in the definition of $Y$ gives, for $n\ge0$,
\begin{equation}\label{eq:AH_rec}
	\begin{aligned}
		(n+1)a_{n+1}&=\sum_{k=0}^na_k+\sum_{j=0}^MC_jQ_{j,n}[d],\\
		R_0^2y_n&=\sum_{j=0}^MC_jQ_{j,n}[a+2\varepsilon d]\\
		&\quad+4\varepsilon\sum_{j=0}^MC_jP_{j,n-1}[y],\\
		(n+1)d_{n+1}&=\sum_{k=0}^nd_k+y_n,
	\end{aligned}
\end{equation}
with $a_0=\alpha e^{g_0}$ and $d_0=a_0/R_0$. 

Because Eq.~\eqref{eq:AH_ode} contains $\tilde R$ only through its square, the system also admits a solution corresponding to the second root $G_-=(1+R)/(2\varepsilon)$ of $G-\varepsilon G^2=S$. This root is incompatible with the MGF normalization $F_0(0)=1$, since $G_-(0)=1/\varepsilon$. 
The coefficients corresponding to the second root are unbounded, whereas those corresponding to the admissible root tend to zero (Supporting Information). In exact arithmetic, solving the recurrence with the initial values given above yields the solution corresponding to the admissible root. However, rounding errors during forward evaluation can introduce a contribution from the second solution.

Since the physical coefficients tend to zero and $a_0$ is known exactly, approximate coefficients $\widehat a_n,\widehat d_n$ are obtained from Eq.~\eqref{eq:AH_rec} by imposing the boundary conditions
\begin{equation}\label{eq:A_boundary}
	\widehat a_0=a_0=\alpha e^{g_0},\qquad
	\widehat a_J=0,
\end{equation}
where $J$ is an auxiliary order greater than the highest index of the required coefficients.
Since $r_0=1$, the cumulative sums in Eq.~\eqref{eq:AH_rec} can be expressed as
\begin{equation*}
	\begin{aligned}
		\sum_{k=0}^{n}a_k
		&=P_{0,n}[a+2\varepsilon d]-2\varepsilon P_{0,n}[d],\\
		\sum_{k=0}^{n}d_k
		&=P_{0,n}[d].
	\end{aligned}
\end{equation*}
The quantities required at the beginning of order $n$ can thus be arranged as
\begin{equation*}
	\begin{aligned}
		\bm x_n:=\big(&a_n,d_n,\\
		&\{P_{j,n-1}[d],Q_{j,n-1}[d],\\
		&\phantom{\{}P_{j,n-1}[a+2\varepsilon d],\\
		&\phantom{\{}Q_{j,n-1}[a+2\varepsilon d],
		P_{j,n-1}[y]\}_{j=0}^{M}\big)^\top.
	\end{aligned}
\end{equation*}
For fixed model parameters and $\alpha$, each component of $\bm x_{n+1}$ is a linear combination of the components of $\bm x_n$, with $y_n$ evaluated as an intermediate quantity at each step. The recurrences in Eqs.~\eqref{eq:rational_filters} and~\eqref{eq:AH_rec} can therefore be written as $\bm x_{n+1}=\mathsf T_n\bm x_n$. Let $\bm\ell_n$ be the vector such that the terminal coefficient $a_J$ is given by
\begin{equation*}
	a_J=\bm\ell_n^\top\bm x_n,\qquad 0\le n\le J.
\end{equation*}
Since $a_J$ is the first component of $\bm x_J$, $\bm\ell_J=(1,0,\ldots,0)^\top$. For preceding orders, substitution of $\bm x_{n+1}=\mathsf T_n\bm x_n$ gives
\begin{equation*}
	a_J=\bm\ell_{n+1}^\top\mathsf T_n\bm x_n
	=(\mathsf T_n^\top\bm\ell_{n+1})^\top\bm x_n.
\end{equation*}
Thus, the vectors $\bm\ell_n$ can be obtained from the adjoint backward recurrence
\begin{equation*}
	\bm\ell_n=\mathsf T_n^\top\bm\ell_{n+1},
\end{equation*}
which can be evaluated without forming $\mathsf T_n$, by applying the transposes of the linear maps in reverse order.

Let $\widehat{\bm x}_n$ denote the state corresponding to the approximate coefficients. The imposed terminal condition $\widehat a_J=0$ is thus equivalent to $\bm\ell_n^\top\widehat{\bm x}_n=0$ at each order, a homogeneous constraint invariant under nonzero rescaling of $\bm\ell_n$ during backward evaluation. At $n=0$, the auxiliary sums with index $-1$ vanish and the constraint reduces to $\ell_{0,1}a_0+\ell_{0,2}\widehat d_0=0$, giving
\begin{equation*}
	\widehat d_0=-\frac{\ell_{0,1}}{\ell_{0,2}}a_0,
\end{equation*}
provided $\ell_{0,2}\ne0$.

For $1\le n\le J$, one component of $\widehat{\bm x}_n$ can be computed from the constraint instead of from the corresponding component of $\mathsf T_{n-1}\widehat{\bm x}_{n-1}$,
\begin{equation*}
	\widehat x_{n,k}=-\frac{\sum_{i\ne k}\ell_{n,i}\widehat x_{n,i}}
	{\ell_{n,k}},
\end{equation*}
where $\ell_{n,k}\ne0$. Imposing this constraint at each order limits the contribution of the second solution introduced by rounding errors.

Since $a_n=\alpha\E[\phi_n(T;\alpha)]$ and $|\phi_n|\le1$, the physical coefficients satisfy $|a_n|\le\alpha$. From this inequality and the sensitivity of the coefficients to the terminal value, a bound in exact arithmetic on the sum of the absolute errors in the retained coefficients $a_n$ due to the condition $\widehat a_J=0$ is derived (Supporting Information). A sufficient condition for the adequacy of $J$ is that this bound, divided by $\max_{n<K}|\widehat a_n|$, does not exceed the chosen tolerance.

\subsection{Recurrence relations for the temporal basis functions}\label{sec:psi_rec}

For $I>0$, $\Psi_n$ can be evaluated recursively starting from $\Psi_0=(2/\alpha)h_1(t;0,I,2/\alpha)$ [Eq.~\eqref{eq:Psi_GG}]. Substitution of the expression for $h_1$ from Ref.~\cite{Sanchez2026b} gives
\begin{equation}\label{eq:Psi0}
	\Psi_0(t;\alpha,I)=\frac12\exp\!\left(\frac{\alpha^2I}{8}-\frac{\alpha t}{2}\right)
	\operatorname{erfc}\!\left(\frac{\alpha I/2-t}{\sqrt{2I}}\right).
\end{equation}
From Eqs.~18.9.13 and 18.9.23 of Ref.~\cite{NIST:DLMF}, one obtains $L_n'(x)=-\sum_{j<n}L_j(x)$, and hence $\phi_n'=-\alpha\phi_n/2-\alpha\sum_{j<n}\phi_j$.
Differentiating Eq.~\eqref{eq:Psi_int} with respect to $t$, using $\partial_t g_I(t-t')=-\partial_{t'}g_I(t-t')$, and integrating by parts in $t'$ gives
\begin{equation*}
	\frac{\dd\Psi_n}{\dd t}
	=g_I(t)+\int_0^\infty\phi_n'(t';\alpha)
	g_I(t-t')\,\dd t',
\end{equation*}
where the boundary term follows from $\phi_n(0)=1$ and the fact that $\phi_n(t';\alpha)g_I(t-t')$ tends to zero as $t'\to\infty$.
Substituting the expression for $\phi_n'$ and identifying the resulting integrals with the corresponding $\Psi_j$ gives
\begin{equation*}
	\alpha I\frac{\dd\Psi_n}{\dd t}
	=\alpha Ig_I(t)-\frac{\alpha^2I}{2}\Psi_n
	-\alpha^2I\sum_{j<n}\Psi_j.
\end{equation*}
Alternatively, using $I\partial_t g_I(t-t')=-(t-t')g_I(t-t')$ in the time derivative of Eq.~\eqref{eq:Psi_int} and expressing the resulting product $\alpha t'\phi_n$ in terms of $\phi_{n-1}$, $\phi_n$, and $\phi_{n+1}$ via the three-term Laguerre recurrence~\cite[Eq.~18.9.1 and Table~18.9.1]{NIST:DLMF} gives
\begin{equation*}
	\begin{aligned}
		\alpha I\frac{\dd\Psi_n}{\dd t}
		={}&(2n+1-\alpha t)\Psi_n\\
		&-(n+1)\Psi_{n+1}-n\Psi_{n-1}.
	\end{aligned}
\end{equation*}
Equating the two expressions for $\alpha I\,\dd\Psi_n/\dd t$ gives
\begin{equation}\label{eq:Psi_rec}
	\begin{aligned}
		(n+1)\Psi_{n+1}={}&(2n+1+B)\Psi_n-n\Psi_{n-1}\\
		&+C\sum_{j<n}\Psi_j-\alpha I g_I(t),
		\qquad n\ge0,
	\end{aligned}
\end{equation}
where $B:=-\alpha t+\alpha^2I/2$, $C:=\alpha^2I$, and $\Psi_{-1}:=0$.
As $I\to0^+$ for fixed $t>0$, Eq.~\eqref{eq:Psi_rec} reduces to the standard three-term Laguerre recurrence~\cite[Eq.~18.9.1 and Table~18.9.1]{NIST:DLMF}. For $I=0$, $\Psi_n=\phi_n$ for $t\ge0$ and can thus be evaluated directly using this recurrence, with $\Psi_0=e^{-\alpha t/2}$, whereas for $t<0$ all $\Psi_n$ vanish.

For $I>0$, forward evaluation of Eq.~\eqref{eq:Psi_rec} can amplify rounding errors. Subtracting the recurrence at order $n-1$ from that at order $n$ eliminates the inhomogeneous term and reduces the difference of the cumulative sums to $\Psi_{n-1}$, giving
\begin{equation}\label{eq:Psi_hom_rec}
	\begin{aligned}
		(n+1)\Psi_{n+1}={}&(3n+1+B)\Psi_n\\
		&-(3n-1+B-C)\Psi_{n-1}\\
		&+(n-1)\Psi_{n-2},\qquad n\ge1.
	\end{aligned}
\end{equation}
From Eqs.~\eqref{eq:f0_series} and~\eqref{eq:Psi_int}, it follows that $\alpha\Psi_n$ are the Laguerre expansion coefficients of the square-integrable function $t'\mapsto g_I(t-t')$ on $[0,\infty)$. Hence, $\Psi_n\to0$ as $n\to\infty$. This motivates imposing the terminal condition $\widehat\Psi_J=0$ for an approximate sequence $\widehat\Psi_n$.

As in Section~\ref{sec:coeff_rec}, the terminal condition is propagated backward. For this purpose, Eq.~\eqref{eq:Psi_hom_rec} is rewritten in terms of the differences $\Delta_n:=\Psi_n-\Psi_{n-1}$, giving
\begin{equation}\label{eq:Delta_rec}
	\begin{aligned}
		(n+1)\Delta_{n+1}={}&(2n+B)\Delta_n\\
		&-(n-1)\Delta_{n-1}+C\Psi_{n-1}.
	\end{aligned}
\end{equation}

For the approximate sequence, let $\widehat\Delta_n:=\widehat\Psi_n-\widehat\Psi_{n-1}$.
The terminal condition $\widehat\Psi_J=0$ is equivalent to
\begin{equation*}
	\widehat\Delta_J=-\widehat\Psi_{J-1}.
\end{equation*}
To express this condition in terms of quantities of lower order, Eq.~\eqref{eq:Delta_rec} is applied to the approximate sequence at $n=J-1$, giving
\begin{equation*}
	\begin{aligned}
		J\widehat\Delta_J={}&(2J-2+B)\widehat\Delta_{J-1}\\
		&-(J-2)\widehat\Delta_{J-2}+C\widehat\Psi_{J-2}.
	\end{aligned}
\end{equation*}
Substituting $\widehat\Delta_J=-\widehat\Psi_{J-1}$ and using $\widehat\Psi_{J-1}=\widehat\Psi_{J-2}+\widehat\Delta_{J-1}$ yields
\begin{equation*}
	\begin{aligned}
		(3J-2+B)\widehat\Delta_{J-1}
		={}&-(J+C)\widehat\Psi_{J-2}\\
		&+(J-2)\widehat\Delta_{J-2}.
	\end{aligned}
\end{equation*}
Both the relation $\widehat\Delta_J=-\widehat\Psi_{J-1}$ and the relation just obtained for $\widehat\Delta_{J-1}$ can be written in the general form
\begin{equation}\label{eq:Psi_constraint}
	S_n\widehat\Delta_n
	=P_n\widehat\Psi_{n-1}+Q_n\widehat\Delta_{n-1},
\end{equation}
with $(P_J,Q_J,S_J)=(-1,0,1)$ and
$(P_{J-1},Q_{J-1},S_{J-1})=(-(J+C),J-2,3J-2+B)$.

Since $(P_J,Q_J,S_J)$ are known, a recurrence relating $(P_n,Q_n,S_n)$ to $(P_{n+1},Q_{n+1},S_{n+1})$ would allow the coefficients at all lower orders to be determined, starting with $n=J-1$.
To derive this recurrence, consider the constraint at order $n+1$,
\begin{equation}\label{eq:Psi_constraint_next}
	S_{n+1}\widehat\Delta_{n+1}
	=P_{n+1}\widehat\Psi_n+Q_{n+1}\widehat\Delta_n,
\end{equation}
and Eq.~\eqref{eq:Delta_rec} applied to the approximate sequence,
\begin{equation*}
	\begin{aligned}
		(n+1)\widehat\Delta_{n+1}
		={}&(2n+B)\widehat\Delta_n\\
		&-(n-1)\widehat\Delta_{n-1}
		+C\widehat\Psi_{n-1}.
	\end{aligned}
\end{equation*}
Multiplying Eq.~\eqref{eq:Psi_constraint_next} by $n+1$ and Eq.~\eqref{eq:Delta_rec} for the approximate sequence by $S_{n+1}$ gives identical left-hand sides.
Equating the resulting right-hand sides eliminates $\widehat\Delta_{n+1}$.
Substituting $\widehat\Psi_n=\widehat\Psi_{n-1}+\widehat\Delta_n$ and collecting terms gives
\begin{equation*}
	\begin{aligned}
		&\bigl[(2n+B)S_{n+1}
		-(n+1)(P_{n+1}+Q_{n+1})\bigr]\widehat\Delta_n\\
		&=\bigl[(n+1)P_{n+1}-CS_{n+1}\bigr]
		\widehat\Psi_{n-1}\\
		&\quad+(n-1)S_{n+1}\widehat\Delta_{n-1}.
	\end{aligned}
\end{equation*}
Identifying the coefficients of the constraint at order $n$ gives
\begin{equation*}
	\begin{aligned}
		P_n&=(n+1)P_{n+1}-CS_{n+1},\\
		Q_n&=(n-1)S_{n+1},\\
		S_n&=(2n+B)S_{n+1}\\
		&\quad-(n+1)(P_{n+1}+Q_{n+1}).
	\end{aligned}
\end{equation*}
The coefficients $(P_n,Q_n,S_n)$ can thus be obtained recursively in decreasing order, starting from $n=J$, without prior knowledge of the values of the approximate sequence $\widehat\Psi_n$.
A common nonzero rescaling of $P_n,Q_n,S_n$ leaves the constraint unchanged.

The approximate sequence $\widehat\Psi_n$ can then be reconstructed in increasing order using Eq.~\eqref{eq:Psi_constraint}.
For $0\le n\le m<J$, $\widehat\Psi_n=\Psi_n$ is imposed, with $\Psi_0$ evaluated from Eq.~\eqref{eq:Psi0} and the subsequent terms obtained recursively from Eq.~\eqref{eq:Psi_rec}, starting with $\Psi_{-1}=0$.
For $n=m+1,\ldots,J$, solving Eq.~\eqref{eq:Psi_constraint} for $\widehat\Delta_n$ and using its definition gives
\begin{equation*}
	\begin{aligned}
		\widehat\Delta_n&=
		\frac{P_n\widehat\Psi_{n-1}+Q_n\widehat\Delta_{n-1}}{S_n},\\
		\widehat\Psi_n&=\widehat\Psi_{n-1}+\widehat\Delta_n,
	\end{aligned}
\end{equation*}
provided $S_n\ne0$. Since $Q_1=0$, $\widehat\Delta_0$ is not required at $n=1$, so this reconstruction also applies for $m=0$.

For any finite linear combination $f=\sum_{n<K}c_n\Psi_n$ with nonzero coefficient vector $\bm c$, the error due to the approximate terminal condition satisfies, in exact arithmetic (Supporting Information), \begin{equation}\label{eq:Psi_boundary_bound}
	\frac{|f-\widehat f|}{\|\bm c\|_\infty}
	\le
	\frac12\operatorname{erfc}\!\left(-\frac{t}{\sqrt{2I}}\right)
	\frac{\sum_{n<K}|w_n|}{|w_J|},
\end{equation}
where $\widehat f=\sum_{n<K}c_n\widehat\Psi_n$,
and $w_{n+1}$ is obtained from Eq.~\eqref{eq:Psi_hom_rec} with $\Psi$ replaced by $w$ for $n\ge m+1$, with $w_n=0$ for $-1\le n\le m$ and $w_{m+1}=1$, assuming $w_J\ne0$.

\subsection{Derivatives with respect to physical parameters}\label{sec:derivatives}

At fixed $\alpha$, the retention parameters and $D_{\mathrm{eff}}$ enter the density expansion only through $a_n$, whereas $I$ enters only through $\Psi_n$. Let $p\in\{\Lambda_1,\ldots,\Lambda_M,\theta_1,\ldots,\theta_M,D_{\mathrm{eff}},I\}$. For $I>0$ and $p\ne I$, differentiation of Eq.~\eqref{eq:fT_conv} gives $\partial_p f_I=(\partial_p f_0)*g_I$.

Direct differentiation of Eq.~\eqref{eq:fT_series} with respect to $I$ gives a series in $\partial_I\Psi_n$ rather than $\Psi_n$. To retain the same basis functions, $\partial_I f_I$ can instead be expressed as the convolution of a function independent of $I$ with $g_I$. Using $\partial_I g_I=\tfrac12\partial_t^2 g_I$ and $\partial_t^2g_I(t-t')=\partial_{t'}^2g_I(t-t')$, two integrations by parts give
\begin{equation}\label{eq:dI_ibp}
	\begin{aligned}
		\partial_I f_I(t)
		&=\frac12\int_0^\infty f_0(t')\,\partial_{t'}^2g_I(t-t')\,\dd t'\\
		&=\frac12\int_0^\infty f_0''(t')\,g_I(t-t')\,\dd t'.
	\end{aligned}
\end{equation}
The boundary terms at infinity vanish, as do those at zero because $f_0$ is smooth on $\mathbb R$ and vanishes for $t<0$, so $f_0(0)=f_0'(0)=0$. The limit of $\partial_I f_I(t)$ as $I\to0^+$ is $f_0''(t)/2$, which is also the right derivative of $f_I(t)$ with respect to $I$ at zero.

Let $c_n^{(p)}$ denote the coefficient of $\phi_n$ in the expansion of $\partial_p f_0$ for $p\ne I$ and of $f_0''/2$ for $p=I$. For $p\ne I$, $c_n^{(p)}=\partial_p a_n$. Convolving these expansions with $g_I$ term by term, as in Section~\ref{sec:injection}, gives
\begin{equation}\label{eq:dfT_dI}
	\frac{\partial f_I(t)}{\partial p}
	=\sum_{n=0}^\infty c_n^{(p)}\Psi_n(t;\alpha,I).
\end{equation}
At $I=0$, Eq.~\eqref{eq:dfT_dI} holds with $\Psi_n=\phi_n$ for $t\ge0$ and $\Psi_n=0$ for $t<0$.

Let $F_{p,0}(z):=\left.\partial_p F_I(z)\right|_{I=0}$. Applying the transformation in Eq.~\eqref{eq:A_gen} gives the generating function of the coefficients $c_n^{(p)}$:
\begin{equation}\label{eq:deriv_gen}
	\sum_{n=0}^\infty c_n^{(p)}w^n
	=\frac{\alpha}{1-w}F_{p,0}(z(w)).
\end{equation}
At fixed $x$, $v$, and $z$, implicit differentiation of Eq.~\eqref{eq:G_quad}, using $1-2\varepsilon G=R$, gives $\partial_p G=(\partial_p S)/R$ for the retention parameters and $\partial_\varepsilon G=G^2/R$. From Eq.~\eqref{eq:F0_FT}, $\partial_p F_I=F_I\,\partial_p G$ for $p\ne I$. Using these relations, the expression for $S$ in Eq.~\eqref{eq:S_def}, and $D_{\mathrm{eff}}=xv\varepsilon$, together with direct differentiation of $F_I$ with respect to $I$, yields
\begin{equation}\label{eq:MGF_derivs}
	\begin{aligned}
		\frac{\partial F_I}{\partial\Lambda_j}&=\frac{\theta_j z}{1-\theta_j z}\frac{F_I}{R},&
		\frac{\partial F_I}{\partial\theta_j}&=\frac{\Lambda_j z}{(1-\theta_j z)^2}\frac{F_I}{R},\\
		\frac{\partial F_I}{\partial D_{\mathrm{eff}}}&=\frac{G^2}{xv}\frac{F_I}{R},&
		\frac{\partial F_I}{\partial I}&=\frac{z^2}{2}F_I.
	\end{aligned}
\end{equation}

For the retention parameters, substituting the derivatives of $F_I$ in Eq.~\eqref{eq:MGF_derivs} at $I=0$ into Eq.~\eqref{eq:deriv_gen}, and using $\alpha F_0(z(w))/(1-w)=A(w)$ and $A(w)/\tilde R(w)=H(w)$, gives
\begin{equation*}
	\begin{aligned}
		\sum_{n=0}^\infty c_n^{(\Lambda_j)}w^n
		&=H(w)\frac{\theta_j z(w)}{1-\theta_j z(w)},\\
		\sum_{n=0}^\infty c_n^{(\theta_j)}w^n
		&=H(w)\frac{\Lambda_j z(w)}{(1-\theta_j z(w))^2}.
	\end{aligned}
\end{equation*}
For the first rational factor, Eq.~\eqref{eq:Sj_rational} can be used directly. For the second, Eqs.~\eqref{eq:w_map} and~\eqref{eq:beta_r_def} give $1-\theta_j z(w)=(1+\beta_j)(1-r_jw)/(1-w)$. Substitution yields
\begin{equation*}
	\begin{aligned}
		\sum_{n=0}^\infty c_n^{(\Lambda_j)}w^n
		&=-\frac{\beta_j}{1+\beta_j}
		(1+w)\frac{H(w)}{1-r_jw},\\
		\sum_{n=0}^\infty c_n^{(\theta_j)}w^n
		&=-\frac{\alpha\Lambda_j}{2(1+\beta_j)^2}
		(1-w^2)\frac{H(w)}{(1-r_jw)^2}.
	\end{aligned}
\end{equation*}

From the definitions in Section~\ref{sec:coeff_rec}, the coefficients of $w^n$ in $H(w)/(1-r_jw)$ and $H(w)/(1-r_jw)^2$ are $P_{j,n}[d]$ and $Q_{j,n}[d]$, respectively. Identifying the coefficients of $w^n$ in the two generating functions gives
\begin{equation}\label{eq:kin_coeffs}
	\begin{aligned}
		c_n^{(\Lambda_j)}&=-\frac{\beta_j}{1+\beta_j}
		\bigl(P_{j,n}[d]+P_{j,n-1}[d]\bigr),\\
		c_n^{(\theta_j)}&=-\frac{\alpha\Lambda_j}{2(1+\beta_j)^2}
		\bigl(Q_{j,n}[d]-Q_{j,n-2}[d]\bigr),
	\end{aligned}
\end{equation}
with negative-index terms set to zero. By Eq.~\eqref{eq:rational_filters}, both sequences through order $K-1$ can be evaluated from the $d_n$ in $O(K)$ operations per mechanism.

For $p=D_{\mathrm{eff}}$, the generating function in Eq.~\eqref{eq:deriv_gen} is $\tilde G^2H/(xv)$. Direct convolution would require the coefficients $g_n$ and $O(K^2)$ operations. The convolution can be avoided by using $c_n^{(D_{\mathrm{eff}})}=\dot a_n/(xv)$, where a dot denotes differentiation with respect to $\varepsilon$.

The approximations to $\dot a_n$ are obtained by differentiating the stabilized recurrence and its boundary conditions with respect to $\varepsilon$ at fixed $\alpha$, $J$, $x$, $v$, and kinetic parameters. From Eq.~\eqref{eq:G_quad} at $z=z(0)$, $\dot g_0=g_0^2/R_0$. Differentiating Eq.~\eqref{eq:A_boundary} therefore gives
\begin{equation*}
	\partial_\varepsilon\widehat a_0=\frac{a_0g_0^2}{R_0},
	\qquad \partial_\varepsilon\widehat a_J=0.
\end{equation*}
Under these conditions, $C_j$, $r_j$, and $s_0$ are independent of $\varepsilon$. The dependence of $\mathsf T_n$ on $\varepsilon$ is confined to $R_0^2=1-4\varepsilon s_0$ and the factors $2\varepsilon$ and $4\varepsilon$.

Differentiating the backward recurrence for $\bm\ell_n$ and the forward recurrence for $\widehat{\bm x}_n$ gives
\begin{equation*}
	\begin{aligned}
		\dot{\bm\ell}_n
		&=\dot{\mathsf T}_n^\top\bm\ell_{n+1}
		+\mathsf T_n^\top\dot{\bm\ell}_{n+1},\\
		\partial_\varepsilon\widehat{\bm x}_{n+1}
		&=\dot{\mathsf T}_n\widehat{\bm x}_n
		+\mathsf T_n\partial_\varepsilon\widehat{\bm x}_n,
	\end{aligned}
\end{equation*}
with $\dot{\bm\ell}_J=\bm 0$ since $\bm\ell_J$ is fixed. Differentiating the constraint $\bm\ell_n^\top\widehat{\bm x}_n=0$ gives
\begin{equation}\label{eq:constraint_deriv}
	\bm\ell_n^\top\partial_\varepsilon\widehat{\bm x}_n
	=-\dot{\bm\ell}_n^\top\widehat{\bm x}_n.
\end{equation}
A common nonzero rescaling of $\bm\ell_n$ and $\dot{\bm\ell}_n$ leaves both constraints unchanged. At $n=0$, the auxiliary sums with index $-1$ vanish and $\partial_\varepsilon\widehat a_0$ is known. Equation~\eqref{eq:constraint_deriv} therefore yields
\begin{equation*}
	\partial_\varepsilon\widehat d_0
	=-\frac{
		\ell_{0,1}\partial_\varepsilon\widehat a_0
		+a_0\partial_\varepsilon\ell_{0,1}
		+\widehat d_0\partial_\varepsilon\ell_{0,2}
	}{\ell_{0,2}},
\end{equation*}
provided $\ell_{0,2}\ne0$.
For $1\le n\le J$, solving Eq.~\eqref{eq:constraint_deriv} for the derivative of the component $k$ selected as in Section~\ref{sec:coeff_rec} gives
\begin{equation*}
	\partial_\varepsilon\widehat x_{n,k}
	=-\frac{
		(\partial_\varepsilon\bm\ell_n)^\top\widehat{\bm x}_n
		+\sum_{i\ne k}\ell_{n,i}\partial_\varepsilon\widehat x_{n,i}
	}{\ell_{n,k}},
\end{equation*}
where $\ell_{n,k}\ne0$.
The resulting approximation is $\widehat c_n^{(D_{\mathrm{eff}})}=(\partial_\varepsilon\widehat a_n)/(xv)$.

For $p=I$, substituting $F_{I,0}(z)=z^2F_0(z)/2$ from Eq.~\eqref{eq:MGF_derivs} into Eq.~\eqref{eq:deriv_gen} and using the definition of $A(w)$ in Eq.~\eqref{eq:A_gen} gives
\begin{equation}\label{eq:CI_def}
	C_I(w):=\frac{z(w)^2}{2}A(w)=\sum_{n=0}^\infty c_n^{(I)}w^n.
\end{equation}
Writing $z(w)^2/2=(\alpha^2/8)[1+4w/(1-w)^2]$, expanding $w/(1-w)^2=\sum_{r\ge1}rw^r$, and using the power series for $A(w)$ in Eq.~\eqref{eq:A_gen}, the coefficient of $w^n$ in the product in Eq.~\eqref{eq:CI_def} is
\begin{equation*}
	c_n^{(I)}=\frac{\alpha^2}{8}
	\left[a_n+4\sum_{k=0}^{n-1}(n-k)a_k\right].
\end{equation*}
For large $n$, substantial cancellation can occur among the low-order contributions. To exclude them, the sum can be rewritten using $f_0(0)=f_0'(0)=0$. 
Since $\phi_k(0;\alpha)=1$ and $\phi_k'(0;\alpha)=-\alpha(k+1/2)$, evaluation of Eq.~\eqref{eq:f0_series} and its first derivative at zero gives
\begin{equation*}
	\begin{aligned}
		0=f_0(0)&=\sum_{k=0}^\infty a_k,\\
		0=f_0'(0)&=-\alpha\sum_{k=0}^\infty ka_k
		-\frac{\alpha}{2}\sum_{k=0}^\infty a_k.
	\end{aligned}
\end{equation*}
Since $\sum_{k=0}^\infty a_k=0$, the second equality gives $\sum_{k=0}^\infty ka_k=0$. Consequently,
\begin{equation*}
	\sum_{k=0}^\infty(n-k)a_k
	=n\sum_{k=0}^\infty a_k-\sum_{k=0}^\infty ka_k=0.
\end{equation*}
Separating the terms with $k<n$ and $k>n$ gives
\begin{equation*}
	\sum_{k=0}^{n-1}(n-k)a_k
	=\sum_{k=n+1}^\infty(k-n)a_k,
\end{equation*}
so that
\begin{equation}\label{eq:I_coeff_backward}
	c_n^{(I)}=\frac{\alpha^2}{8}
	\left[a_n+4\sum_{k=n+1}^{\infty}(k-n)a_k\right].
\end{equation}
For large $n$, the terms in this sum are much smaller than the heavily weighted low-order terms in the original sum, reducing the loss of precision due to cancellation. The error due to omission of terms with $k\ge K_{\max}$ in Eq.~\eqref{eq:I_coeff_backward} can be made arbitrarily small by increasing $K_{\max}$. To avoid evaluating a separate weighted sum for each $n$, two auxiliary sums are introduced. For $K_{\max}\ge K$ coefficients $a_k$, define
\begin{equation*}
	\begin{aligned}
		S_1(n)&:=\sum_{k=n+1}^{K_{\max}-1}a_k,\\
		S_2(n)&:=\sum_{k=n+1}^{K_{\max}-1}(k-n)a_k.
	\end{aligned}
\end{equation*}
Both sums vanish at $n=K_{\max}-1$. Decreasing $n$ by one adds $a_n$ to each sum and increases each previous weight in $S_2$ by one. Hence,
\begin{equation*}
	\begin{aligned}
		S_1(n-1)&=S_1(n)+a_n,\\
		S_2(n-1)&=S_2(n)+S_1(n-1).
	\end{aligned}
\end{equation*}
Given the $K_{\max}$ coefficients $a_k$, the approximations $c_n^{(I)}\simeq(\alpha^2/8)[a_n+4S_2(n)]$ for $0\le n<K$ can thus all be evaluated in $O(K_{\max})$ operations.
The error due to omitting the terms with $k\ge K_{\max}$ from the sum in Eq.~\eqref{eq:I_coeff_backward} is included in the spectral comparison in Section~\ref{sec:controls}.

For $I>0$, differentiation of the $K$-term approximation to $f_I$ with respect to $I$ can differ from the $K$-term approximation to $\partial_I f_I$ because the boundary terms in Eq.~\eqref{eq:dI_ibp} need not vanish when $f_0$ is replaced by its truncated expansion.

The expressions for $c_n^{(\Lambda_j)}$ and $c_n^{(\theta_j)}$ in Eq.~\eqref{eq:kin_coeffs} are linear in $d$. Hence, the errors due to the approximate terminal condition $\widehat a_J=0$ are given by the same expressions with $d$ replaced by $d-\widehat d$. For $p=I$, the same argument applies to Eq.~\eqref{eq:I_coeff_backward} with the sum truncated at $K_{\max}-1$ and $a$ replaced by $a-\widehat a$. This accounts for the error due to the terminal condition but not for the omission of terms with $k\ge K_{\max}$. For $p=D_{\mathrm{eff}}$, the corresponding error due to the condition $\widehat a_J=0$ is $\partial_\varepsilon(a_n-\widehat a_n)/(xv)$. From the expressions for $a_n-\widehat a_n$ and $d_n-\widehat d_n$, computable bounds on these errors are derived in the Supporting Information, without requiring knowledge of the exact sequences.

\subsection{Selection of the Laguerre expansion parameters}\label{sec:controls}

Let $K$ denote the number of retained terms in the expansions of the density and its parameter derivatives, and $K_{\max}\ge K$ the number of coefficients $a_n$ retained when approximating $c_n^{(I)}$ by truncating the sum in Eq.~\eqref{eq:I_coeff_backward}.
The expansion coefficients depend on $\alpha$ but are independent of $I$. Assuming exact evaluation of the basis functions, let $e_0$ denote the difference between the exact density or parameter derivative at $I=0$ and its $K$-term approximation evaluated with the computed coefficients. With the same coefficients, the corresponding error at $I>0$ is $e_0*g_I$. Since $g_I$ is nonnegative and normalized,
\begin{equation}\label{eq:convolution_bound}
	\|e_0*g_I\|_\infty\le\|e_0\|_\infty\|g_I\|_1
	=\|e_0\|_\infty,
\end{equation}
where $\|\cdot\|_\infty$ denotes the supremum norm on $\mathbb R$.

Let $a_{n,p}$ denote $a_n$ for the density ($p=0$) and $c_n^{(p)}$ for a derivative. Since $|\phi_n|\le1$, the maximum absolute error due solely to truncation of the exact series is bounded by $\sum_{n\ge K}|a_{n,p}|$ at $I=0$ and hence, by Eq.~\eqref{eq:convolution_bound}, for all $I>0$. Direct evaluation of this bound would require the omitted coefficients.

The accuracy of the finite expansions can instead be assessed by comparison with the exact transforms at $I=0$, without time-domain reference values. For the density, $F_{0,0}:=F_0$. For derivatives, $F_{p,0}$ is obtained from Eq.~\eqref{eq:MGF_derivs}. Let $\widehat a_{n,p}$ denote the computed coefficients. By Eq.~\eqref{eq:phi_mgf}, the transform of the $K$-term approximation at $I=0$ is
\begin{equation}\label{eq:trunc_transform}
	F_{p,0}^{(K)}(z):=\frac{1-w}{\alpha}
	\sum_{n=0}^{K-1}\widehat a_{n,p}w^n,
	\qquad w=\frac{z+\alpha/2}{z-\alpha/2}.
\end{equation}
At each frequency $\omega$, the absolute difference between the exact and approximate transforms at $I>0$ equals the corresponding absolute difference at $I=0$ multiplied by $e^{-I\omega^2/2}\le1$.

On a frequency grid $\mathcal W_d$ covering the frequencies at which any of the requested transforms has appreciable magnitude, define
\begin{equation}\label{eq:spectral_error}
	E_K:=\max_p\frac{\max_{\omega\in\mathcal W_d}|F_{p,0}^{(K)}(i\omega)-F_{p,0}(i\omega)|}
	{\max_{\omega\in\mathcal W_d}|F_{p,0}(i\omega)|},
\end{equation}
where the maximum over $p$ excludes ratios with zero denominator. This discrepancy accounts for errors in the retained coefficients and for omission of the terms with $n\ge K$. The spectral criterion for the adequacy of $\alpha$, $K$, and, when applicable, $K_{\max}$ is that $E_K$ does not exceed the prescribed spectral tolerance.

\section{Conclusions}\label{sec:conclusions}

An exact analytic time-domain solution was derived for the generalized lumped kinetic model of linear chromatography on a semi-infinite column, with advective--dispersive transport and an arbitrary number of first-order retention mechanisms. The expansion coefficients of the elution-time density are given by finite sums involving the physical parameters characterizing transport and retention in the column. The injection-time variance enters only through the temporal basis functions. For impulse injection these are Laguerre functions on $[0,\infty)$, whereas for a Gaussian distribution of injection times with positive variance they are given by finite sums involving parabolic cylinder functions.
The derivatives of the elution-time density with respect to the kinetic parameters of the retention mechanisms, the effective axial dispersion coefficient, and the injection-time variance were obtained as expansions in the basis functions used to represent the density itself.
Recurrence relations were derived for evaluating the expansion coefficients and the basis functions. Once the coefficients are available, the density and its derivatives can be evaluated independently at each requested time.

\section*{Acknowledgement}
This work was supported by the National Scientific and Technical Research Council of Argentina (CONICET).

\linespread{1.05}
\printbibliography
\end{multicols}

\clearpage
	
	\begin{center}
		{\Large\textsf{\textbf{Supporting Information:\\[3pt] Exact Analytic Time-Domain Solution of the Generalized Lumped Kinetic Model of Linear Chromatography}}}\\[8pt]
		{\small\textsf{Hern\'an R. S\'anchez}\\[2pt]
			Instituto de F\'isica de L\'iquidos y Sistemas Biol\'ogicos, UNLP-CONICET, La Plata, 1900, Argentina}
	\end{center}
	
\noindent Bounds on the errors due to the approximate terminal conditions in the recurrences of Section~3 are derived here. The notation is that of the main text.
	
\section{Independent solutions and bounds on errors due to terminal conditions}
	
	\textbf{Expansion coefficients: independent solutions.} Replacing $\tilde R$ by $-\tilde R$ in the definitions of $A$ and $H$ gives a second solution of the coupled differential equations of Section~3.1, namely $A_-=\alpha e^{\tilde G_-}/(1-w)$ and $H_-=-A_-/\tilde R$, where $\tilde G_-=(1+\tilde R)/(2\varepsilon)$. The two solutions are linearly independent and span the solution space of the coupled system. As $w\to1^-$, $\tilde S\sim-\alpha\tau/(1-w)$, so $A_-$ grows faster than any power of $(1-w)^{-1}$. Its coefficients cannot be bounded, since bounded coefficients would imply $A_-=O((1-w)^{-1})$. In contrast, Parseval's identity applied to the expansion of $f_0\in L^2(0,\infty)$ gives $\sum_n a_n^2=\alpha\int_0^\infty f_0^2(t)\,\dd t<\infty$, hence $a_n\to0$.
	
	\textbf{Error due to the terminal condition on $a_n$.} Let $u_n,v_n$ satisfy the same coupled recurrences as $a_n,d_n$, with $u_0=0$, $v_0=1$, and all auxiliary sums with index $-1$ equal to zero. Since the physical and approximate sequences have the same initial coefficient $a_0$, linearity gives $a_n-\widehat a_n=(d_0-\widehat d_0)u_n$. At $n=J$, $\widehat a_J=0$, so $a_J=(d_0-\widehat d_0)u_J$. For $u_J\ne0$, define the scaled sensitivities to the terminal value, $a_{n,b}:=\alpha u_n/u_J$ and $d_{n,b}:=\alpha v_n/u_J$. Then
	\begin{equation}\label{eq:S_A_bdy_err}
		\begin{aligned}
			a_n-\widehat a_n&=\frac{a_J}{\alpha}a_{n,b},\\
			d_n-\widehat d_n&=\frac{a_J}{\alpha}d_{n,b},
		\end{aligned}
		\qquad n\le J.
	\end{equation}
	 With $\|\cdot\|_1$ denoting the sum of absolute values over the retained orders, $|a_J|\le\alpha$ (Section~3.1) gives
	\begin{equation}\label{eq:S_A_l1_bound}
		\|\bm a-\widehat{\bm a}\|_1\le\|\bm a_b\|_1=\frac{\alpha}{|u_J|}\sum_{n<K}|u_n|.
	\end{equation}
	The sequences $u_n$ and $v_n$ are independent of $J$ and can be evaluated using the coupled forward recurrences.

\textbf{Error due to the terminal condition on $\Psi_n$.}

For fixed coefficients $c_n$, representing either $a_n$ for
the density or $c_n^{(p)}$ for a parameter derivative, let
\begin{equation*}
	f=\sum_{n<K}c_n\Psi_n,\qquad
	\widehat f=\sum_{n<K}c_n\widehat\Psi_n.
\end{equation*}
The error due to the approximate terminal condition is
\begin{equation*}
	f-\widehat f
	=\sum_{n<K}c_n(\Psi_n-\widehat\Psi_n).
\end{equation*}

Since the starting values through order $m$ are exact, the differences $e_n:=\Psi_n-\widehat\Psi_n$ vanish for
$-1\le n\le m$. For $m+1\le n<J$, subtraction of the homogeneous recurrences for $\Psi_n$ and $\widehat\Psi_n$
(Section~3.2) gives
\begin{equation*}
		(n+1)e_{n+1}=(3n+1+B)e_n-(3n-1+B-C)e_{n-1}+(n-1)e_{n-2}.
\end{equation*}
Thus, $e_{m+1}$ is the only undetermined starting value
for this recurrence.

To determine how $e_{m+1}$ propagates to subsequent orders,
define an auxiliary sequence $w_n$ with $w_n=0$ for
$-1\le n\le m$. At order $m+1$, prescribe a nonzero value,
chosen as $w_{m+1}=1$ for convenience. All subsequent terms
are obtained from the same homogeneous recurrence,
\begin{equation*}
		(n+1)w_{n+1}=(3n+1+B)w_n-(3n-1+B-C)w_{n-1}+(n-1)w_{n-2},\qquad n\ge m+1.
\end{equation*}
By construction, $e_j=e_{m+1}w_j$ holds for $-1\le j\le m+1$,
since both sides vanish for $j\le m$ and $w_{m+1}=1$.
If $m+1<J$, evaluating both recurrences at $n=m+1$ and using
$e_m=e_{m-1}=w_m=w_{m-1}=0$ gives
\begin{align*}
	(m+2)e_{m+2}&=(3m+4+B)e_{m+1},\\
	(m+2)w_{m+2}&=3m+4+B,
\end{align*}
so $e_{m+2}=e_{m+1}w_{m+2}$.

Whenever $e_j=e_{m+1}w_j$ holds for three consecutive orders
$j=n-2,n-1,n$ (with $m+1\le n<J$), substituting these
relations into the recurrence for $e_{n+1}$ gives
\begin{align*}
	(n+1)e_{n+1}
	&=e_{m+1}\bigl[(3n+1+B)w_n\\
	&\quad -(3n-1+B-C)w_{n-1}\\
	&\quad +(n-1)w_{n-2}\bigr]\\
	&=e_{m+1}(n+1)w_{n+1},
\end{align*}
where the last equality follows from the recurrence for $w_n$.
Hence, $e_{n+1}=e_{m+1}w_{n+1}$.
Since the relation holds initially for $-1\le j\le m+1$,
applying this step successively for $n=m+1,m+2,\ldots,J-1$
yields
\begin{equation*}
	e_n=e_{m+1}w_n,\qquad -1\le n\le J.
\end{equation*}

At $n=J$, the imposed terminal condition
$\widehat\Psi_J=0$ gives
\begin{equation*}
	\Psi_J=e_{m+1}w_J.
\end{equation*}
Therefore, for $w_J\ne0$,
\begin{equation*}
	\Psi_n-\widehat\Psi_n
	=\Psi_J\frac{w_n}{w_J}.
\end{equation*}

Consequently,
\begin{equation*}
	|f-\widehat f|
	=\frac{|\Psi_J|}{|w_J|}
	\left|\sum_{n<K}c_nw_n\right|
	\le
	\frac{|\Psi_J|}{|w_J|}
	\|\bm c\|_\infty\sum_{n<K}|w_n|.
\end{equation*}

From the defining convolution and $|\phi_J|\le1$,
\begin{align*}
	|\Psi_J(t)|
	&\le\int_0^\infty
	|\phi_J(t';\alpha)|g_I(t-t')\,\dd t'\\
	&\le\int_0^\infty g_I(t-t')\,\dd t'
	=\frac12\erfc\!\left(-\frac{t}{\sqrt{2I}}\right).
\end{align*}
Thus, for $\bm c\ne\bm 0$,
\begin{equation}\label{eq:S_Psi_err}
	\frac{|f-\widehat f|}{\|\bm c\|_\infty}
	\le
	\frac12\erfc\!\left(-\frac{t}{\sqrt{2I}}\right)
	\frac{\sum_{n<K}|w_n|}{|w_J|}.
\end{equation}
Since the bound on the normalized error is independent of $\bm c$, the same bound applies to the expansions of the density and its parameter derivatives.

\textbf{Derivatives with respect to the kinetic parameters of the retention mechanisms and $I$.}

Since $d_n-\widehat d_n=(a_J/\alpha)d_{n,b}$ and $P_{j,n}$ and $Q_{j,n}$ are linear in $d$,
\begin{equation*}
	\begin{aligned}
		P_{j,n}[d]-P_{j,n}[\widehat d]
		&=P_{j,n}[d-\widehat d]\\
		&=\frac{a_J}{\alpha}P_{j,n}[d_b],\\
		Q_{j,n}[d]-Q_{j,n}[\widehat d]
		&=Q_{j,n}[d-\widehat d]\\
		&=\frac{a_J}{\alpha}Q_{j,n}[d_b].
	\end{aligned}
\end{equation*}
Consequently, the expressions for $c_n^{(p)}$ in Section~3.3 give, for $p\in\{\Lambda_j,\theta_j\}$,
\begin{equation*}
	c_n^{(p)}-\widehat c_n^{(p)}
	=\frac{a_J}{\alpha}c_{n,b}^{(p)},
\end{equation*}
where
\begin{equation*}
	\begin{aligned}
		c_{n,b}^{(\Lambda_j)}
		&:=-\frac{\beta_j}{1+\beta_j}
		\bigl(P_{j,n}[d_b]+P_{j,n-1}[d_b]\bigr),\\
		c_{n,b}^{(\theta_j)}
		&:=-\frac{\alpha\Lambda_j}{2(1+\beta_j)^2}
		\bigl(Q_{j,n}[d_b]-Q_{j,n-2}[d_b]\bigr).
	\end{aligned}
\end{equation*}

For $p=I$, let $\widetilde c_n^{(I)}$ denote the coefficient obtained by truncating the infinite sum for $c_n^{(I)}$ in Section~3.3 at $K_{\max}-1$ while retaining the exact $a_k$. Since $a_k-\widehat a_k=(a_J/\alpha)a_{k,b}$,
\begin{equation*}
	\begin{aligned}
		\widetilde c_n^{(I)}-\widehat c_n^{(I)}
		&=\frac{\alpha^2}{8}\left[
		a_n-\widehat a_n
		+4\sum_{k=n+1}^{K_{\max}-1}(k-n)
		(a_k-\widehat a_k)
		\right]\\
		&=\frac{a_J}{\alpha}\frac{\alpha^2}{8}
		\left[
		a_{n,b}
		+4\sum_{k=n+1}^{K_{\max}-1}(k-n)a_{k,b}
		\right]\\
		&=\frac{a_J}{\alpha}c_{n,b}^{(I)}.
	\end{aligned}
\end{equation*}
Since $|a_J|\le\alpha$, summation over the retained coefficients gives
\begin{equation}\label{eq:S_kin_bound}
	\begin{aligned}
		\|\bm c^{(p)}-\widehat{\bm c}^{(p)}\|_1
		&\le\|\bm c_b^{(p)}\|_1,
		\qquad p\in\{\Lambda_j,\theta_j\},\\
		\|\widetilde{\bm c}^{(I)}-\widehat{\bm c}^{(I)}\|_1
		&\le\|\bm c_b^{(I)}\|_1.
	\end{aligned}
\end{equation}
The latter bound excludes the error due to omission of the terms with $k\ge K_{\max}$.

\textbf{Derivative with respect to the effective axial dispersion coefficient.}
At fixed $\alpha$, $J$, $x$, $v$, and retention parameters, $\partial_\varepsilon u_n$ and $\partial_\varepsilon v_n$ are obtained by differentiating the forward recurrence, with $\partial_\varepsilon u_0=\partial_\varepsilon v_0=0$.
Differentiating $a_{n,b}=\alpha u_n/u_J$ gives
\begin{equation*}
	\partial_\varepsilon a_{n,b}
	=\frac{\alpha}{u_J}
	\left(
	\partial_\varepsilon u_n
	-\frac{u_n}{u_J}\partial_\varepsilon u_J
	\right).
\end{equation*}
Differentiating Eq.~\eqref{eq:S_A_bdy_err} gives
\begin{equation*}
	\partial_\varepsilon(a_n-\widehat a_n)
	=\frac{\partial_\varepsilon a_J}{\alpha}a_{n,b}
	+\frac{a_J}{\alpha}\partial_\varepsilon a_{n,b}.
\end{equation*}
Since $|a_J|\le\alpha$, it remains to obtain a bound on $|\partial_\varepsilon a_J|$.

The inverse Gaussian density of $T_m$ is
\begin{equation*}
	f_{T_m}(t_m)
	=\sqrt{\frac{\tau}{4\pi\varepsilon t_m^3}}
	\exp\!\left[-\frac{(t_m-\tau)^2}
	{4\varepsilon\tau t_m}\right].
\end{equation*}
Its logarithmic derivative with respect to $\varepsilon$ is
\begin{equation*}
	\ell_\varepsilon(t_m)
	:=\partial_\varepsilon\log f_{T_m}(t_m)
	=-\frac{1}{2\varepsilon}
	+\frac{(t_m-\tau)^2}{4\varepsilon^2\tau t_m}.
\end{equation*}
Differentiation of the normalization integral gives
\begin{equation*}
	0=\partial_\varepsilon
	\int_0^\infty f_{T_m}(t_m)\,\dd t_m
	=\E[\ell_\varepsilon(T_m)].
\end{equation*}
Hence,
\begin{equation*}
	\E\!\left[
	\frac{(T_m-\tau)^2}{4\varepsilon^2\tau T_m}
	\right]
	=\frac{1}{2\varepsilon}.
\end{equation*}
Since the quantity inside this expectation is nonnegative,
the triangle inequality gives
\begin{equation*}
	\E[|\ell_\varepsilon(T_m)|]
	\le\frac{1}{2\varepsilon}
	+\E\!\left[
	\frac{(T_m-\tau)^2}{4\varepsilon^2\tau T_m}
	\right]
	=\frac{1}{\varepsilon}.
\end{equation*}

The conditional distribution of $T$ given $T_m$ is independent of $\varepsilon$. Therefore, differentiation of
$a_n=\alpha\E[\phi_n(T;\alpha)]$ gives
\begin{equation*}
	\begin{aligned}
		\partial_\varepsilon a_n
		&=\alpha\int_0^\infty
		\E[\phi_n(T;\alpha)\mid T_m=t_m]\,
		\partial_\varepsilon f_{T_m}(t_m)\,\dd t_m\\
		&=\alpha\E[\phi_n(T;\alpha)\ell_\varepsilon(T_m)].
	\end{aligned}
\end{equation*}
Since $|\phi_n|\le1$,
\begin{equation*}
	|\partial_\varepsilon a_n|
	\le\alpha\E[|\ell_\varepsilon(T_m)|]
	\le\frac{\alpha}{\varepsilon}.
\end{equation*}
Using this bound at $n=J$ together with $|a_J|\le\alpha$ gives
\begin{equation*}
	|\partial_\varepsilon(a_n-\widehat a_n)|
	\le\frac{|a_{n,b}|}{\varepsilon}
	+|\partial_\varepsilon a_{n,b}|.
\end{equation*}
Since $c_n^{(D_{\mathrm{eff}})}-\widehat c_n^{(D_{\mathrm{eff}})}
=\partial_\varepsilon(a_n-\widehat a_n)/(xv)$,
summing over the retained coefficients gives
\begin{equation}\label{eq:S_D_bound}
	\|\bm c^{(D_{\mathrm{eff}})}
	-\widehat{\bm c}^{(D_{\mathrm{eff}})}\|_1
	\le\frac{1}{xv}
	\left(
	\|\partial_\varepsilon\bm a_b\|_1
	+\frac{\|\bm a_b\|_1}{\varepsilon}
	\right).
\end{equation}

	\textbf{Normalized bounds.} Since $|\Psi_n|\le1$ for all $I\ge0$, Eqs.~\eqref{eq:S_A_l1_bound}, \eqref{eq:S_kin_bound}, and~\eqref{eq:S_D_bound} also bound the absolute errors in the corresponding $K$-term expansions due to the condition $\widehat a_J=0$, assuming exact evaluation of the basis functions. For these bounds, a sufficient condition for the adequacy of $J$ is that each bound, divided by the infinity norm of the corresponding vector of retained computed coefficients, does not exceed the prescribed tolerance. The bound in Eq.~\eqref{eq:S_Psi_err} for the error due to $\widehat\Psi_J=0$ is already normalized and is compared directly with the prescribed tolerance. The required orders satisfy $J\ge K$ (and $J\ge K_{\max}$ when computing the coefficients $c_n^{(I)}$). These bounds concern exact arithmetic and exclude rounding errors and errors due to truncating the expansions of the density and its derivatives at $K$ terms.

\end{document}